\pdfoutput=1
\PassOptionsToPackage{unicode}{hyperref}
\PassOptionsToPackage{hyphens}{url}
\PassOptionsToPackage{dvipsnames,svgnames,x11names}{xcolor}
\documentclass[
  10pt,
]{article}
\usepackage{amsmath,amssymb}
\usepackage[T1]{fontenc}
\usepackage{lmodern}
\usepackage[utf8]{inputenc}
\usepackage{textcomp} 
\IfFileExists{upquote.sty}{\usepackage{upquote}}{}
\IfFileExists{microtype.sty}{
  \usepackage[]{microtype}
  \UseMicrotypeSet[protrusion]{basicmath} 
}{}
\makeatletter
\@ifundefined{KOMAClassName}{
  \IfFileExists{parskip.sty}{%
    \usepackage{parskip}
  }{
    \setlength{\parindent}{0pt}
    \setlength{\parskip}{6pt plus 2pt minus 1pt}}
}{
  \KOMAoptions{parskip=half}}
\makeatother
\usepackage{xcolor}
\usepackage[margin=1in]{geometry}
\usepackage{longtable,booktabs,array}
\usepackage{calc} 
\usepackage{etoolbox}
\makeatletter
\patchcmd\longtable{\par}{\if@noskipsec\mbox{}\fi\par}{}{}
\makeatother
\IfFileExists{footnotehyper.sty}{\usepackage{footnotehyper}}{\usepackage{footnote}}
\makesavenoteenv{longtable}
\providecommand{\tightlist}{%
  \setlength{\itemsep}{0pt}\setlength{\parskip}{0pt}}
\usepackage{booktabs,longtable,array}

\IfFileExists{bookmark.sty}{\usepackage{bookmark}}{\usepackage{hyperref}}
\IfFileExists{xurl.sty}{\usepackage{xurl}}{} 
\hypersetup{
  colorlinks=true,
  linkcolor={Maroon},
  filecolor={Maroon},
  citecolor={Blue},
  urlcolor={Blue},
  pdfcreator={LaTeX via pandoc}}

\title{Reconstructing a published La--Fe--Si thermodynamic description from its printed tables: transcription errors, a descriptor test against microstructure data, and failed re-optimisation attempts}
\author{I. Radulov}
\date{24 November 2026}

\begin{document}
\maketitle

\hypertarget{abstract}{%
\section{Abstract}\label{abstract}}

Thermodynamic descriptions of La(Fe,Si)$_{13}$ magnetocaloric alloys exist as
CALPHAD assessments, but they are usually available only as printed
parameter tables. We rebuilt the La--Fe--Si description of Feng et
al.~(2023) from its Table 5 and checked our working copy against the
page images of the paper. The check found three sign errors in our
transcription, in the $\tau_{4}$, $\tau_{5}$ and $\tau_{6}$ rows and none in the cubic and
tetragonal 1:13 phases $\tau_{1}$ and $\tau_{2}$. The printed table is unambiguous, so
these are errors of the working copy, not of the assessment. A second
and larger defect lay in our own merge builder, which dropped
pure-element terms and produced a spurious driving force of +84.7
kJ/mol-atom instead of 1.76. We then tested a driving-force descriptor
against dark-phase area fractions from a suction-cast annealing series.
The correlation (Spearman $\rho$ = $-$0.457) had the predicted sign but did not
reach the registered threshold of $-$0.5, so the test is inconclusive.
Three re-optimisation variants for $\tau_{1}$ and $\tau_{2}$ were tried in sequence
against published phase-equilibrium data, each with stated acceptance
criteria; the later variants were chosen after earlier ones failed, and
none met its criteria. The sign-corrected published $\tau_{1}$/$\tau_{2}$ description
remains the best available.

\hypertarget{introduction}{%
\section{1. Introduction}\label{introduction}}

La(Fe,Si)$_{13}$ alloys are among the best-studied magnetocaloric materials,
and their processing is delicate: the cubic 1:13 phase forms by a
peritectic reaction, so annealed samples often contain $\alpha$-Fe and La-rich
phases that depend on silicon content and heat treatment. A reliable
thermodynamic description would help to explain and predict this
behaviour. One exists: Feng et al.~(2023) assessed the La--Fe--Si system
with the cubic and tetragonal 1:13 phases ($\tau_{1}$, $\tau_{2}$) and four further
ternary phases ($\tau_{3}$--$\tau_{6}$) {[}Calphad 83 (2023) 102643{]}. Independent
phase-equilibrium data come from Niitsu and Kainuma (2012)
{[}Intermetallics 20 (2012) 160--169, DOI
10.1016/j.intermet.2011.06.005{]}, who measured phase equilibria in the
system by EPMA, XRD and DSC across three isothermal sections (1173, 1373
and 1573 K) and two vertical sections (La(Fe$_{1-y}$Si$_y$)$_{13}$ and
Fe$_{95}$Si$_5$--La$_{33}$.$_3$Fe$_{33}$.$_3$Si$_{33}$.$_3$). ``Independent'' is meant in the sense of
an experimental source; Section 4 returns to how far it is independent
of the assessment.

A published assessment is usually available to later users only as a
printed table of parameters. Using it means transcribing the table into
a database file, and that step has its own failure modes. This note
reports what happened when we rebuilt the La--Fe--Si description from
its printed table and then used it for three purposes: checking the
transcription, testing a derived descriptor against our own
microstructure data, and asking whether the public equilibrium data
allow a better description of $\tau_{1}$ and $\tau_{2}$.

We make no claim about the quality of the published assessment itself.
The three sign errors we report are errors of our working copy, found by
an independent check against the printed pages. The note is not a new
assessment and uses no new equilibrium measurements. It reports one
descriptor test, one stopped refit and the defects found on the way,
because each is a concrete case of what can go wrong when published
thermodynamic data are reused without access to the original database
file.

\hypertarget{reconstruction-and-transcription-check}{%
\section{2. Reconstruction and transcription
check}\label{reconstruction-and-transcription-check}}

\hypertarget{what-was-rebuilt}{%
\subsection{2.1 What was rebuilt}\label{what-was-rebuilt}}

From Table 5 of the paper we built a self-contained database for the
liquid, fcc and bcc solutions, the Fe--Si compounds, the six La--Si
compounds with Fe solubility, and $\tau_{1}$ and $\tau_{2}$. It does not contain $\tau_{3}$--$\tau_{6}$,
which could not be reconstructed (Section 2.4 and Section 5), nor the
B2/D0$_3$ ordering of Fe--Si (printed in Table 5 and activated only in the
check of Section 2.5). The B2/D0$_3$ ordering parameters of Fe--Si are
recoverable from Table 5 (Ohnuma et al.), apart from two D0$_3$ energies
taken from the source assessment, and once activated leave the
driving-force descriptor essentially unchanged. At the composition
La(Fe$_{11}$.$_5$Si$_1$.$_5$) and 1373 K the formation energy of $\tau_{1}$ relative to the
pure elements is $-$20.99 kJ/mol-atom. With $\tau_{1}$ and $\tau_{2}$ suspended, the
competing assemblage is bcc (0.802) + $\alpha$-LaSi$_2$(Fe) (0.198), and $\tau_{1}$ lies
1.76 kJ/mol-atom below it. We call this difference the driving force D
(Section 3).

Two small differences between Table 5 and the individual binary
assessments the paper builds on were recorded and not changed. The T
coefficient of LaSi (B27) is printed as $-$15.4 against $-$15.45 per atom in
the source binary, a rounding that amounts to 69 J/mol-atom at 1373 K.
The bcc Fe--Si interaction parameters printed in Table 5 are those of
Ohnuma et al.~(2012), which Feng et al.~state they adopted for Fe--Si
(L$^0$ = $-$180000 + 47.8494$\cdot$T, L$^1$ = $-$32198, L$^2$ = +15882.8, Tc 504, $\beta$ 1.07).
They differ by about 200--660 J/mol-atom at 1373 K (2--20 at.\% Si,
lower) from the Fe--Si assessment of Cui and Jung (2017), the file we
had first compared them with; this is a difference between two published
Fe--Si assessments and not a refit by Feng et al.

\hypertarget{transcription-check-against-the-page-images}{%
\subsection{2.2 Transcription check against the page
images}\label{transcription-check-against-the-page-images}}

We compared the working copy row by row with the page images of Table 5
(pages 7--9, the last one rotated), at 130 dpi and, for disputed rows,
at 300 dpi on cropped regions. All blocks matched except three rows,
each with a flipped sign.

\begin{longtable}[]{@{}llll@{}}
\toprule\noalign{}
Phase & Parameter & Printed in the paper & Working copy \\
\midrule\noalign{}
\endhead
\bottomrule\noalign{}
\endlastfoot
$\tau_{4}$ & G(La:Fe:Fe) & +10001 $-$ 5.002$\cdot$T & $-$10001 $-$ 5.002$\cdot$T \\
$\tau_{5}$ & G(La:Fe:Si) & +48500 $-$ 13.6$\cdot$T & $-$48500 $-$ 13.6$\cdot$T \\
$\tau_{6}$ & L(La:Si,Fe:Si,Fe) & $-$65006.5 + 10$\cdot$T & +65006.5 + 10$\cdot$T \\
\end{longtable}

The six rows for $\tau_{1}$ and $\tau_{2}$ matched exactly, as did the liquid,
solution-phase, Fe--Si and La--Si rows (74 of the 77 rows counted in
all). The errors are therefore in the working copy and not in the paper.
The probable origin is the text layer of the PDF, where a lost minus
sign can be read as a plus. The check was not blind: the earlier
transcription was already known when the pages were read, so the
discrepancies were found against it, not confirmed by it. Two printed
signs look odd physically (G($\tau_{5}$, La:Fe:Si) is positive for a supposedly
stable end-member), and we recorded them as printed and flagged them.
The rule was to correct only clear transcription errors and not to
second-guess the assessment.

The errors do not touch $\tau_{1}$, $\tau_{2}$ or any parameter used in the descriptor
test of Section 3, since the production database contains no $\tau_{3}$--$\tau_{6}$.
They would have affected any calculation that used the uncorrected
$\tau_{4}$--$\tau_{6}$ rows.

\hypertarget{a-defect-in-our-own-merge-builder}{%
\subsection{2.3 A defect in our own merge
builder}\label{a-defect-in-our-own-merge-builder}}

The larger error was ours and was not a transcription error. A first
descriptor, computed from the three binary assessments plus the ternary
terms of Table 5, gave +84.7 kJ/mol-atom, against $-$21.0 kJ/mol-atom for
the formation energy of $\tau_{1}$. It was not a unit slip: rebuilding the
combination reproduced G(all phases) = $-$91.4 and G($\tau_{1}$/$\tau_{2}$ suspended) =
$-$6.7 kJ/mol-atom. The competing value lay 63.7 kJ/mol-atom above the
mixture of the pure elements in their reference states ($-$70.4
kJ/mol-atom at 1373 K). A mixture of pure elements is an admissible
state, so an equilibrium cannot lie above it, and the competing
``equilibrium'' was not a thermodynamic result.

The cause was that the merged database had lost the pure-element
end-member parameters of the solution phases. At 1373 K G(BCC\_A2, Fe),
G(DHCP, La), G(DIAMOND\_A4, Si) and G(LIQUID, Fe) all returned exactly 0
instead of $-$70194, $-$106858, $-$49705 J/mol and a liquid value. The source
binaries carry them and evaluate correctly. The compounds kept their
absolute terms, so the solution phases stood about 70 kJ too high and $\tau_{1}$
won by default. Further defects were a missing species union (without it
no parameters were written), duplicated end-members (pycalphad sums
duplicates, doubling unary energies), and Fe-substitution terms for the
La--Si compounds that had to be scaled per formula unit, because Table 5
is per mole of atoms.

After the fixes, the merged build FeLa-23Su + LaSi-10Zho + FeSi-12Ohn
(the files are named after first author and year: Su et al.~2023, Zhou
et al.~2010, Ohnuma et al.~2012; FeSi-17Cui is Cui and Jung 2017) with
the Fe-substitution terms gives D = 1762 J/mol-atom, matching the
self-contained build (1761). The combination with FeSi-17Cui, which we
had first taken as the faithful one, gives 2069; the Fe--Si parameters
printed in Table 5 are those of FeSi-12Ohn (Section 2.5), so the
FeSi-12Ohn build is the faithful one. Over the 20 combinations of binary
files the corrected driving force lies between 1.76 and 5.56 kJ/mol-atom
(mean 3.71), with the La--Si file the main source of the spread. An
earlier check had declared the merge faithful because merged and
self-contained values of the formation energy of $\tau_{1}$ agreed to 0.2
J/mol-atom. That quantity does not depend on the solution-phase
references, so the check could not detect the defect. The physical bound
(no equilibrium above the pure-element mixture) found it in minutes. The
lesson is a rule to apply every time: after merging or transcribing a
database, check that no calculated equilibrium lies above the mixture of
the pure elements in their reference states. The check needs no
reference data and takes minutes.

The nine binary files of the band, with their sources, are:

\begin{longtable}[]{@{}
  >{\raggedright\arraybackslash}p{(\columnwidth - 4\tabcolsep) * \real{0.3333}}
  >{\raggedright\arraybackslash}p{(\columnwidth - 4\tabcolsep) * \real{0.3333}}
  >{\raggedright\arraybackslash}p{(\columnwidth - 4\tabcolsep) * \real{0.3333}}@{}}
\toprule\noalign{}
\begin{minipage}[b]{\linewidth}\raggedright
File
\end{minipage} & \begin{minipage}[b]{\linewidth}\raggedright
System
\end{minipage} & \begin{minipage}[b]{\linewidth}\raggedright
Source
\end{minipage} \\
\midrule\noalign{}
\endhead
\bottomrule\noalign{}
\endlastfoot
FeLa-09Pov & Fe--La & Povoden-Karadeniz et al.~(2009), La--Fe--O
assessment, J. Phase Equilib. Diffus. 30, 351--366 \\
FeLa-23Su & Fe--La & Su et al.~(2023), Calphad 80, 102506 \\
LaSi-10Zho & La--Si & Zhou et al.~(2010), J. Alloys Compd. 490,
253--259 \\
LaSi-20Xu & La--Si & Xu et al.~(2020), J. Am. Ceram. Soc. 103,
3812--3825 \\
FeSi-12Ohn & Fe--Si & Ohnuma et al.~(2012), ISIJ Int. 52, 540--548
(dataset by B. Hallstedt, modified 2021 for GES6) \\
FeSi-14Yua & Fe--Si & Yuan et al.~(2014), Calphad 44, 54--61 \\
FeSi-17Cui & Fe--Si & Cui and Jung (2017), Calphad 56, 108--125 \\
FeSi-23Wit & Fe--Si & Witusiewicz et al.~(2023), J. Alloys Compd. 935,
168118 \\
FeSi-91Lac-LB & Fe--Si & Lacaze and Sundman (1991), Metall. Trans. A 22,
2211--2223, as in Landolt-Börnstein Vol. 3, liquid modified by Miettinen
(1998), Calphad 22, 231--256 \\
\end{longtable}

\hypertarget{ux3c4ux2083ux3c4ux2086-remain-unreconstructed}{%
\subsection{2.4 $\tau_{3}$--$\tau_{6}$ remain
unreconstructed}\label{ux3c4ux2083ux3c4ux2086-remain-unreconstructed}}

After the sign corrections we repeated the reconstruction of $\tau_{3}$--$\tau_{6}$
under three readings of the missing reference convention: the printed
value alone, the printed value per formula unit plus site-weighted GHSER
terms, and the printed value per atom plus GHSER. The reference terms
and the site ratios are not printed in the paper. We compared the 21
nominal alloys of Table 6 of the paper at 1373 K with the experimental
phase sets and with the calculation given there.

\begin{longtable}[]{@{}
  >{\raggedright\arraybackslash}p{(\columnwidth - 8\tabcolsep) * \real{0.2000}}
  >{\raggedright\arraybackslash}p{(\columnwidth - 8\tabcolsep) * \real{0.2000}}
  >{\raggedright\arraybackslash}p{(\columnwidth - 8\tabcolsep) * \real{0.2000}}
  >{\raggedright\arraybackslash}p{(\columnwidth - 8\tabcolsep) * \real{0.2000}}
  >{\raggedright\arraybackslash}p{(\columnwidth - 8\tabcolsep) * \real{0.2000}}@{}}
\toprule\noalign{}
\begin{minipage}[b]{\linewidth}\raggedright
Case
\end{minipage} & \begin{minipage}[b]{\linewidth}\raggedright
Exact phase set vs experiment
\end{minipage} & \begin{minipage}[b]{\linewidth}\raggedright
Exact vs paper's calculation
\end{minipage} & \begin{minipage}[b]{\linewidth}\raggedright
Mean Jaccard
\end{minipage} & \begin{minipage}[b]{\linewidth}\raggedright
$\tau$ found where reported
\end{minipage} \\
\midrule\noalign{}
\endhead
\bottomrule\noalign{}
\endlastfoot
no $\tau_{3}$--$\tau_{6}$ & 5/21 & 7/21 & 0.51 & 0/12 \\
printed value only, or + site-weighted GHSER & 5/21 & 7/21 & 0.51 &
0/12 \\
printed value per atom + GHSER & 0/21 & 0/21 & 0.19 & 2/12 \\
\end{longtable}

In the first two readings the phases never become stable (at the two
alloys examined, $\tau_{5}$ and $\tau_{4}$ lie 53 and 28 kJ/mol-atom above the hull); in
the third $\tau_{4}$ takes over and the diagram breaks. Alloys 12, 19 and 20 of
Table 6 (at least) have B2 or D0$_3$ in their phase sets, which our build
does not contain, so the counts above are not a clean measure of the
published parameters for these alloys. The earlier conclusion that
$\tau_{3}$--$\tau_{6}$ cannot be reconstructed from the printed table therefore stands,
now on a clean transcription. The sign errors were real but were not the
missing information. Fitting a free offset per phase would be
calibration, not reconstruction, and we did not do it.

\hypertarget{b2d0ux2083-ordering-of-fesi}{%
\subsection{2.5 B2/D0$_3$ ordering of
Fe--Si}\label{b2d0ux2083-ordering-of-fesi}}

Table 5 prints the BCC\_B2 block and the four-sublattice D0$_3$ block of
Fe--Si, taken from Ohnuma et al.~They are the parameters of the file
FeSi-12Ohn ($\Delta$G(B2, FeSi) = $-$10672.1, $\Delta$G(D0$_3$, Fe$_3$Si) = $-$3350, $\Delta$Tc(D0$_3$) =
65, $\Delta$$\beta$(D0$_3$) = 0.2). Two D0$_3$ energies are used in the block but have no
value in Table 5: $\Delta$G(B32, Fe$_2$Si$_2$), which is 0 in the Ohnuma file, and
$\Delta$G(D0$_3$, FeSi$_3$), which is equal to $\Delta$G(D0$_3$, Fe$_3$Si) in that file and 0 in
the file of Cui and Jung. It matters only for ordering on the Si-rich
side and is not tested here. Feng et al.~state that B2 and D0$_3$ were not
displayed at the Fe--Si end but ``added during the calculation
process''; the mechanism is not described.

We added the ordered phases of FeSi-12Ohn to the merged build FeLa-23Su
+ LaSi-10Zho + FeSi-12Ohn as separate phases that contain no lanthanum,
with one change: the vacancy site ratio of the four-sublattice phase was
set from 1 to 3 so that pycalphad accepts the partition against A2
(vacancies carry no energy, so nothing else changes). In pycalphad
0.11.2 this reproduces the two-sublattice and four-sublattice results of
the file: the ordering contribution to the energy of bcc is zero up to
15 at.\% Si at 1323--1473 K, and $-$109, $-$79, $-$53 and $-$32 J/mol-atom at 20
at.\% Si at 1323, 1373, 1423 and 1473 K (the four-sublattice model gives
0 above 1373 K, an unexplained difference between the two models).

\emph{Effect on D.} In the competing assemblage of the 15 conditions the
bcc phase holds only 3.7--8.2 at.\% Si, far below the ordered region. D
is unchanged at 14 of the 15 conditions and differs by +3.7 J/mol-atom
at one (x = 1.4, 1200 $^\circ$C), where the assemblage found with the ordered
phases present differs from the one without them; we did not follow this
up. The registered $\rho$ was not recomputed, since D is the same to within
this difference.

\emph{Effect on Table 6.} At 1373 K, alloys 19, 12 and 20, which have B2
or D0$_3$ in the experiment or in the calculation of Feng et al., change as
follows. Without the ordered phases all three show a disordered bcc
phase. With them, alloy 19 (La$_4$Fe$_{73}$Si$_{23}$) gives $\tau_{2}$ + B2, as in experiment
and in the calculation of Feng et al.~Alloy 20 (La$_3$Fe$_{71}$Si$_{26}$) gives $\tau_{2}$ +
a four-sublattice ordered phase whose sublattices 3 and 4 differ
(D0$_3$-type), as in experiment (D0$_3$ + $\tau_{2}$); Feng et al.~calculate $\tau_{2}$ + B2.
Alloy 12 (La$_2$Fe$_{66}$Si$_{32}$) gives B2 (0.67 by phase amount) + $\tau_{2}$ (0.28) +
Fe$_2$Si (0.05), against Fe$_2$Si + $\tau_{2}$ in experiment and Fe$_2$Si + $\tau_{2}$ + D0$_3$ in
the calculation of Feng et al.; without ordering Fe$_2$Si is 0.61. These
are three single-composition checks, not a re-run of the 21-alloy
benchmark of Section 2.4, which would need $\tau_{3}$--$\tau_{6}$.

\hypertarget{descriptor-test-against-microstructure-data}{%
\section{3. Descriptor test against microstructure
data}\label{descriptor-test-against-microstructure-data}}

\hypertarget{microstructure-data}{%
\subsection{3.1 Microstructure data}\label{microstructure-data}}

The test uses a series of suction-cast LaFe$_{13-x}$Si$_x$ plates with x = 1.2,
1.4, 1.6, 1.8 and 2.0, annealed for 12 h at 1050, 1150 and 1200 $^\circ$C,
which gives 15 conditions. The samples were prepared by the author and a
student, who also did the imaging (acknowledgements). Samples are
identified here only by composition and heat treatment, so that anyone
can prepare a series of their own; as with every experimental series,
other samples will not give identical numbers. Backscattered-electron
images were taken at 2000$\times$ and 15 kV. For each condition the area
fraction of a dark phase was measured in two independent fields of view
of about 55 $\times$ 37 $\mu$m, with the same thresholds for every image: Gaussian
smoothing, matrix grey level taken as the histogram mode, pores
excluded, and dark phase defined as grey values more than four
matrix-noise standard deviations below the mode. The two fields agree
within a factor of 1.6 or better (typically within 20 \%) for the 10
conditions with at least 3 \% dark phase; the low values (below about 2
\%) are less reproducible in relative terms. Changing the threshold
changes the absolute areas by about a factor of two but not their order.
The dark phase is not identified: the electron beam was larger than the
particles, so EDX could not resolve them, and we do not claim it is
$\alpha$-Fe.

The pattern is not monotonic in temperature. For x = 1.4 and 1.8 the
dark phase is lowest at 1150 $^\circ$C, for x = 1.6 at 1050--1100 $^\circ$C, while x =
1.2 never becomes clean and x = 2.0 stays at 6 \% or more. The window
moves with silicon content. At 1150 $^\circ$C the x = 1.6 sample is dirty in
both fields (about 10--11 \%), although it is clean at 1050 and 1100 $^\circ$C.
It was first suspected to be a bad file, because an earlier micrograph
of this composition looked clean; the second field reproduced it, so it
is kept as a result. A possible explanation, not tested here, is that at
1150 $^\circ$C this composition lies beyond the stability window of the
metastable 1:13 phase, which then decomposes again. We read the
low-temperature, short-time side as kinetics (dendritic $\alpha$-Fe still
dissolving) and the high-temperature side as decomposition of the
metastable 1:13 phase, where a thermodynamic descriptor could in
principle say something.

\hypertarget{descriptor-and-registration}{%
\subsection{3.2 Descriptor and
registration}\label{descriptor-and-registration}}

The descriptor is the driving force D(x, T): the Gibbs energy of the
competing assemblage, with $\tau_{1}$ and $\tau_{2}$ suspended, minus that of $\tau_{1}$, at the
nominal composition and the anneal temperature, per mole of atoms. It is
computed from the self-contained database of Section 2 with no fitting
to the microstructure data. The prediction was that a larger D means a
more stable 1:13 phase and therefore less dark phase, so that Spearman's
$\rho$ between D and the dark-phase area should be negative. The 20
merged-binary combinations of Section 2.3 serve as a robustness band,
not as the primary result. The composition is taken as stoichiometric
1:13; the nominal lanthanum excess (La 1.10 in the main series, 1.07 in
the replicate) is not an input.

The test was registered before the descriptor existed (note frozen on 16
November 2026, sha256 71abaac1\ldots47e8). The registration fixed the
data, the descriptor, a gate and the verdicts. The gate required D to
vary by at least 0.05 kJ/mol-atom across the 15 conditions and to
separate the five x values; otherwise the test would not be run. The
verdicts were: pass if $\rho$ $\le$ $-$0.5, the one-sided permutation p $\le$ 0.05 and
the sign negative in at least 16 of the 20 band combinations; fail if $\rho$
$\ge$ $-$0.3; inconclusive in between. A limit was stated at registration and
must be repeated here: the microstructure data had been seen before, so
the registration covers the descriptor side only and is not a blind
test. The prior we wrote down was a weak relationship, and that a fail
would be informative about the limits of a binary-based descriptor.

\hypertarget{result}{%
\subsection{3.3 Result}\label{result}}

The gate was passed: D varies by 1.58 kJ/mol-atom across the conditions
and separates all five compositions at every temperature. The verdict is
inconclusive.

\begin{longtable}[]{@{}
  >{\raggedright\arraybackslash}p{(\columnwidth - 2\tabcolsep) * \real{0.5000}}
  >{\raggedright\arraybackslash}p{(\columnwidth - 2\tabcolsep) * \real{0.5000}}@{}}
\toprule\noalign{}
\begin{minipage}[b]{\linewidth}\raggedright
Quantity
\end{minipage} & \begin{minipage}[b]{\linewidth}\raggedright
Result
\end{minipage} \\
\midrule\noalign{}
\endhead
\bottomrule\noalign{}
\endlastfoot
Primary Spearman $\rho$ (n = 15) & $-$0.457, permutation p = 0.044
(one-sided) \\
Without the condition with many pores (x = 1.8, 1200 $^\circ$C), n = 14 &
$-$0.495, p = 0.037 \\
Without the condition at x = 1.6, 1150 $^\circ$C (dirty, see Section 3.1), n =
14 & $-$0.446 \\
Band of 20 merged combinations & negative in 20 of 20; $\rho$ from $-$0.46 to
$-$0.40 (median $-$0.42); 16 distinct, see below \\
Within one temperature (n = 5): 1050 / 1150 / 1200 $^\circ$C & $-$0.60 / $-$0.50 /
$-$0.10 \\
Independent replicate (1150 $^\circ$C, n = 5, other batch and imaging) &
+0.10 \\
\end{longtable}

The sign is as predicted and stable across all 20 combinations, but the
magnitude is below the registered bar ($-$0.5), and removing the condition
with many pores also stays just short of it. Removing instead the
condition at x = 1.6 and 1150 $^\circ$C, the one that does not fit a simple
trend with silicon content (Section 3.1), gives $-$0.446, and the sign
stays negative for all band members. The four combinations that use
FeSi-91Lac-LB reproduce those that use FeSi-14Yua to within 0.1
J/mol-atom with identical ranks, so the band holds 16 distinct
combinations, all with negative $\rho$ (median $-$0.42 in both counts). The
permutation p of 0.044 treats the 15 points as independent although they
are 5 compositions $\times$ 3 temperatures, so it is optimistic and carries no
weight beyond the $\rho$ rule. The replicate set shows no correlation, and
with five points we can say no more.

D changes by only 7--81 J/mol-atom (1--3 \%) with temperature at fixed
x, against about 1.6 kJ/mol-atom across the composition range (at 1150
$^\circ$C it rises from 1130 at x = 1.2 to 2648 at x = 2.0), so it is
essentially a monotonic function of silicon content. The correlation is
therefore an x-effect: low-silicon samples are dirtier, which D tracks,
while the non-monotonic pattern in temperature and silicon is not
captured. That was expected, since the low-temperature side is kinetic
and $\tau_{3}$--$\tau_{6}$ are absent from the description (the B2/D0$_3$ ordering, printed
in Table 5, is not in the registered build but does not change D,
Section 2.5). Lanthanum was assumed stoichiometric, and the dark-phase
identity and the use of area fraction for volume fraction remain open.
The band is narrow for $\rho$, which depends only on the ordering of D. D
itself varies by a factor of three between binary combinations
(1.76--5.56 kJ/mol-atom at the frozen point), mainly through the La--Si
file.

\textbf{Temperature dependence of the $\tau_{1}$ window.} Along La(Fe$_{1-y}$Si$_y$)$_{13}$
the calculated $\tau_{1}$ single-phase range has its Si-poor boundary at y =
0.085--0.090 and its Si-rich boundary at 0.235--0.240 at every
temperature from 1173 to 1573 K, and is 0.145--0.155 wide. Niitsu and
Kainuma measured Si-poor boundaries of 0.086, 0.096 and 0.162, Si-rich
boundaries of 0.211, 0.229 and 0.279, and widths of 0.125, 0.133 and
0.117 at 1173, 1373 and 1573 K. The reconstruction therefore misses the
shift of the window to higher Si with temperature (calculated shift of
the Si-poor boundary between 1173 and 1573 K: $-$0.005 or 0, measured
+0.076) and is 0.02--0.04 too wide.

All 20 binary combinations give the same flat window. The La--Si file
moves its position by up to 0.02, the five Fe--Si files give identical
windows at the 0.005 grid resolution, and the Fe--La file at most 0.005.
The descriptor compositions (y = 0.092--0.154) lie near the Si-poor
boundary, where the offset is largest, so D is overestimated there.

A first-order estimate uses an experimental boundary interpolated
between the measurements at 1173, 1373 and 1573 K. By it, the shift is
8--19 \% of D at 1050 $^\circ$C, 26--60 \% at 1150 $^\circ$C and 41--93 \% at 1200 $^\circ$C.
If the measured boundary stayed at 0.096 up to 1473 K, the shift would
be 10--24 \% of D at 1150 and 1200 $^\circ$C. The shift is therefore material
at 1150--1200 $^\circ$C if the interpolation is right and borderline if not.
Its direction does not depend on the interpolation. Whether the flat
window is a property of the published assessment or of our
reconstruction cannot be decided without the authors' database. The
result is consistent with D being almost a function of silicon content,
but it does not by itself explain the non-monotonic dark-phase pattern.

One process note. The first band run returned empty values for all 20
combinations because an environment variable pointing to the binary
files was not set and the builder fell back to a hard-coded path. The
empty column was noticed in the test, the run was repeated with the
variable set, and no result from the failed run was reported. The
registered rules were applied without deviation.

\hypertarget{attempted-re-optimisation-of-ux3c4ux2081-and-ux3c4ux2082}{%
\section{4. Attempted re-optimisation of $\tau_{1}$ and
$\tau_{2}$}\label{attempted-re-optimisation-of-ux3c4ux2081-and-ux3c4ux2082}}

The public equilibrium data of Niitsu and Kainuma (2012) were used to
test whether $\tau_{1}$ and $\tau_{2}$ can be improved on the sign-corrected published
parameters. Our transcription has 71 measured equilibria, taken from the
isothermal sections at 1173, 1373 and 1573 K and from equilibria in the
range 1273--1523 K (the vertical sections of the paper). The loss was
the differentiable phase-equilibrium loss of the open-source eqopt
package (Zhang et al.~2026, arXiv:2608.00516; grand potentials of the
stable and unstable phases against an auxiliary chemical potential),
used unmodified. Training used all equilibria at 1173, 1273--1523 and
1573 K. Those at 1373 K were held out. An equilibrium was used only if
all its phases exist in the database. Three variants were tried in
sequence. Each had acceptance criteria written before its run (see the
disclosure below for variant 3). The later variants were chosen after
the earlier ones failed.

\begin{enumerate}
\def\labelenumi{\arabic{enumi}.}
\tightlist
\item
  \textbf{Twelve corrections} (constant and T term on G(La:Fe), G(La:Si)
  and L(La:Fe,Si) of $\tau_{1}$ and $\tau_{2}$), minimal regulariser. 24 equilibria were
  usable (17 training, 7 held out). Criteria: training loss $\le$ 90 \% of a
  parameter-frozen baseline (C1); held-out loss $\le$ 105 \% (C2); $\tau_{1}$ stable
  at La(Fe$_{11}$.$_5$Si$_1$.$_5$) with its window still overlapping the measured one
  (C3); corrections $\le$ 20 kJ/mol and $\le$ 10 J/mol/K (C4). Result: 90.2 \%
  and 840 \%, and $\tau_{1}$ dropped from single-phase to 21 \% of the
  equilibrium by phase amount (with 63 \% fcc and 16 \% LaSi$_2$) at
  La(Fe$_{11}$.$_5$Si$_1$.$_5$) and 1373 K. Rejected.
\item
  \textbf{Six constants}, regulariser weight 1000, the same 24
  equilibria. Result: 98 \% and 107.6 \%. C3 and C4 held. Rejected.
\item
  \textbf{Three effective stoichiometric ternary phases} (LaFe$_2$Si$_2$,
  LaFeSi, LaFeSi$_2$) with fitted energies, plus the six $\tau$ constants. This
  made 47 equilibria usable (30 training, 17 held out). 24 remain
  excluded: LaSi$_2$ variants with ambiguous structure assignment, the
  AlB$_2$-type phase and an undetermined phase. The comparison was against
  a control with the same new phases fitted and $\tau_{1}$/$\tau_{2}$ at the published
  values. C1--C3 held (loss 32 \% and 8 \% of the prior baseline), but
  C4 failed: the fitted T-coefficients of the new phases were 19.6--26.4
  against a bound of 10 J/(mol-atom$\cdot$K). The full fit also did not beat
  the control. Its held-out loss was 104 \% (needed $\le$ 95 \%), and it
  reproduced 3 of 47 equilibria within $\pm$2 at.\% Si and $\pm$1 at.\% La,
  against 4 for the control and 2 for the frozen prior baseline.
  Rejected.
\end{enumerate}

No variant met its criteria. The new-phase energies are effective fit
values, not thermodynamic data. Even the reconstruction with the
published parameters reproduces within these tolerances only 2 of the 24
Niitsu and Kainuma equilibria it can evaluate, and gets the phase set
right at the nominal composition in 5 of the 24 (build FeLa-23Su +
LaSi-10Zho + FeSi-12Ohn; 6 of 24 for the FeSi-17Cui build). The
phase-set count is not corrected for ordered phases that our build lacks
(B2/D0$_3$, Section 2.4). The fitted models reproduce 3 and 4 of 47. The
residuals of $\tau_{1}$ show a trend with temperature (about +2 at.\% Si at 1273
K to $-$1.7 at.\% at 1573 K for the reconstruction), which none of the
variants removes. The trend is consistent with the flat window of
Section 3.3. The sign-corrected published $\tau_{1}$/$\tau_{2}$ parameters were kept,
and the thread was closed. Scripts, frozen rules, fitted values and
summary results are in the code record (Data and code availability); the
residual tables are not released, because they hold the measured
equilibria of Niitsu and Kainuma.

\textbf{Disclosure.} The consolidated pre-registration note for variant
3 was written after that run had started and after partial training
losses had been seen. The note records this.

The result is plausible for reasons we state as expectations and not as
findings. Tie-lines constrain which phases coexist, and so the relative
stability of phases, but not the absolute Gibbs-energy scale of $\tau_{1}$ and
$\tau_{2}$; no calorimetric data enter. All equilibria lie at 1173 K or above,
so parameters fitted to them can drift outside that window. $\tau_{1}$ and $\tau_{2}$
are chemically similar 1:13 phases, and the two-phase field between them
is narrow, so the data have limited leverage on their relative
stability. The published assessment may also already have used these
data: Feng et al.~(2023) cite Niitsu and Kainuma, built their initial
phase diagram on it, and measured the (Fe,Si)-rich part of the 1373 K
section themselves because part of the published section was untested.
They do not state whether the equilibria of Niitsu and Kainuma were
fitting targets. The 1373 K equilibria are therefore held out from our
refit only, and may not be independent of the published assessment. The
1373 K measurements of Feng et al.~are not among our 71 equilibria.
Under these conditions many parameter sets reproduce the same tie-lines,
and a refit against the same points rarely moves the parameters far.

\hypertarget{discussion-and-recommendations}{%
\section{5. Discussion and
recommendations}\label{discussion-and-recommendations}}

\textbf{Best available description.} For $\tau_{1}$ and $\tau_{2}$ the published
parameters with the three sign corrections to the working copy remain
the best description we can reconstruct from public information. $\tau_{3}$--$\tau_{6}$
remain out of reach, because the reference terms and site ratios are not
printed. The B2/D0$_3$ ordering of Fe--Si is printed in Table 5, except for
two D0$_3$ energies that have to be taken from the source assessment; it
was not part of our build (Section 2.1). The original database file
would settle $\tau_{3}$--$\tau_{6}$, and we asked the corresponding authors for it on 23
November 2026, citing the data-availability statement of the paper, to
verify the site ratios and reference conventions of $\tau_{3}$--$\tau_{6}$. At the time
of writing we have received only an automatic acknowledgement, and none
of the conclusions here depends on a reply.

\textbf{What would be needed for a better assessment.} Formation
enthalpies or heat-capacity data for $\tau_{1}$ and $\tau_{2}$, to anchor the absolute
energy scale; phase equilibria below 1173 K, where annealed samples
actually sit; and a clear identification of the dark phase in annealed
samples, which would turn the microstructure comparison from a rank
correlation into a test of a stated phase relation. A descriptor that
depends on temperature and composition more strongly than D does would
also be needed, since D is essentially a function of silicon content.

\textbf{Scope and open scientific questions.} Several limitations
restrict how far the descriptor test and the reconstruction can be
pushed without further data or the original database file.

\begin{itemize}
\tightlist
\item
  \emph{Origin of the flat $\tau_{1}$ window.} Whether the
  temperature-independent $\tau_{1}$ homogeneity range is a property of the
  published assessment or an artefact of our reconstruction cannot be
  decided without the authors' database.
\item
  \emph{Sensitivity of D to the boundary interpolation.} The estimated
  shifts of D from moving to the experimental Si-poor boundary (26--60
  \% at 1150 $^\circ$C and 41--93 \% at 1200 $^\circ$C) depend on interpolating
  between the measured points; holding the boundary at y = 0.096 up to
  1473 K narrows them to 10--24 \%. Both ranges are first-order
  estimates only.
\item
  \emph{Unidentified dark phase and stereology.} The electron beam was
  larger than the particles, so the dark phase could not be identified
  by EDX, and its two-dimensional area fraction is used as a proxy for
  volume fraction.
\item
  \emph{Stoichiometric lanthanum.} All values of D are evaluated at
  ideal 1:13 stoichiometry; the nominal lanthanum excess (La 1.10 in the
  main series, 1.07 in the replicate) is not an input.
\item
  \emph{Weak temperature dependence of D.} D varies by only 7--81
  J/mol-atom (1--3 \%) across the annealing temperatures at fixed x, so
  it acts essentially as a function of silicon content; a descriptor
  with a stronger dependence on temperature and composition would be
  needed to capture the non-monotonic pattern.
\item
  \emph{Non-independence in the permutation test.} The one-sided
  permutation p of 0.044 treats the 15 conditions (5 compositions $\times$ 3
  temperatures) as independent and carries no weight beyond the
  registered $\rho$ threshold.
\item
  \emph{Scope of the registration.} The microstructure data had been
  seen before, so the registration covers the descriptor side only and
  is not a blind test.
\item
  \emph{Independence of the held-out equilibria.} The 1373 K equilibria
  of Niitsu and Kainuma may not be independent of the published
  assessment (Section 4).
\item
  \emph{B2/D0$_3$ ordering.} It is printed in Table 5 but was not part of
  the registered build or of the refits. Added afterwards (Section 2.5),
  it leaves D unchanged at 14 of the 15 conditions (+3.7 J/mol-atom at
  one), because the bcc phase in the competing assemblage holds only
  4--8 at.\% Si; its effect on the refits and on the Table 6 counts was
  not tested.
\item
  \emph{$\tau_{3}$--$\tau_{6}$.} They remain unreconstructed (Section 2.4) and are not
  part of any result here.
\end{itemize}

\textbf{What the process contributed.} Three checks were cheap and each
found something. An independent comparison of a working copy with the
page images found three sign errors that no calculation had flagged. A
physical bound on the merged database, that no equilibrium can lie above
the mixture of the pure elements, exposed a defect of +84.7 kJ/mol-atom
that two earlier checks had missed because they compared quantities that
do not depend on the defective terms. Registering the descriptor test
with its verdict thresholds and its limits before computing it meant
that a correlation of $-$0.457, which looks respectable on its own, could
be reported as inconclusive without argument. Finally, acceptance
criteria written before each refit attempt let us record each attempt as
rejected (for the third, the consolidated note was written after the run
had started); the sequence of attempts itself was not planned in
advance, and the later ones were chosen after earlier failures.

Each of the three failure modes we met when reusing published CALPHAD
parameters from a printed table (a flipped sign, a lost term in a merge,
a convention that is not printed) can occur silently. We suggest that
anyone who transcribes a published table keeps the source images next to
the working copy, checks the result against a physical bound before
using it, and records what they could not reconstruct.

\hypertarget{data-and-code-availability}{%
\section{Data and code availability}\label{data-and-code-availability}}

The scripts for the transcription check, the merge builder, the
descriptor, the test and the refits are in a public repository, each
with its sha256 value, together with versioned Markdown notes that
describe the procedure, the registration and the decisions. The
calculated data (the descriptor tables, the 20-combination band and the
refit results: fitted values, losses and window tables) are released
with them. Tables that contain the measured equilibria of Niitsu and
Kainuma (training and held-out sets, residuals) and all database files
are not released. Data taken from the literature are not redistributed:
the transcribed equilibria of Niitsu and Kainuma and the full Table 5 of
Feng et al.~must be taken from the original papers, and the scripts
quote only the Table 5 rows they need, with attribution. The
self-contained database file is not distributed, and the script that
wrote it cannot be released in a working form: it needs an intermediate
input file that no longer exists. The reproducible equivalent is the
merged build FeLa-23Su + LaSi-10Zho + FeSi-12Ohn, which reproduces the
15 descriptor values of the self-contained build to within about 1
J/mol-atom (Section 2.3); the band, the B2/D0$_3$ check and the refits use
the merged builder, whose script is released. The scripts are released
as they were run, with the paths of the machines on which they ran.

The microstructure images are not published. The area-fraction tables
and the analysis scripts are, so the statistics can be reproduced, but
the tables cannot be re-derived from the images by readers; this is a
limit of reproducibility. The samples are described by composition and
heat treatment, and anyone can prepare and image their own series. The
Markdown notes that record our own calculations and decisions
(procedure, registration, results, ledger entries) are in the public
repository, in anonymised form, with their sha256 values; the frozen
registration and result notes are published unchanged so that the values
can be checked. We do not republish datasets from the literature.
Because the experimental samples of any laboratory differ, results from
other samples are not expected to be identical; the repository gives the
method, so that a reader can prepare their own samples, characterise
them and test how they agree with the prediction. The code and the
calculated data are archived at Zenodo (doi:10.5281/zenodo.24514744;
sha256 of each file in HASHES.txt).

\hypertarget{acknowledgements-and-ai-assistance-statement}{%
\section{Acknowledgements and AI-assistance
statement}\label{acknowledgements-and-ai-assistance-statement}}

We thank V. Brabänder for the microscopy of the samples, done in his
advanced research lab study. We also acknowledge the use of Claude
Sonnet 5.5 (Anthropic) in the preparation of this manuscript and of the
accompanying code; the author reviewed the final content and retains
full responsibility for it.

\hypertarget{references}{%
\section{References}\label{references}}

Cui, S. and Jung, I.-H. (2017). Critical reassessment of the Fe--Si
system. Calphad 56, 108--125. doi:10.1016/j.calphad.2016.11.003

Feng, E., Huang, K., Wang, J., Gan, F., Yao, Q., Lu, Z., Yang, Q., Lu,
Z., Chen, Z., Huang, C., Long, Q., Zhou, H. and Luo, L. (2023).
Thermodynamic assessment of La--Fe--Si systems. Calphad 83, 102643.
doi:10.1016/j.calphad.2023.102643

Lacaze, J. and Sundman, B. (1991). An assessment of the Fe--C--Si
system. Metallurgical Transactions A 22 (10), 2211--2223.
doi:10.1007/BF02664987

Miettinen, J. (1998). Reassessed thermodynamic solution phase data for
ternary Fe--Si--C system. Calphad 22 (2), 231--256.
doi:10.1016/S0364-5916(98)00026-1

Niitsu, K. and Kainuma, R. (2012). Phase equilibria in the Fe--La--Si
ternary system. Intermetallics 20 (1), 160--169.
doi:10.1016/j.intermet.2011.06.005

Ohnuma, I., Abe, S., Shimenouchi, S., Omori, T., Kainuma, R. and Ishida,
K. (2012). Experimental and thermodynamic studies of the Fe--Si binary
system. ISIJ International 52 (4), 540--548.
doi:10.2355/isijinternational.52.540

Povoden-Karadeniz, E., Grundy, A. N., Chen, M., Ivas, T. and Gauckler,
L. J. (2009). Thermodynamic assessment of the La--Fe--O system. Journal
of Phase Equilibria and Diffusion 30 (4), 351--366.
doi:10.1007/s11669-009-9501-6

Su, D., Yang, K. C., Rong, M. H., Liu, P. P., Yao, Q. R., Wang, J.,
Chen, Q., Rao, G. H. and Zhou, H. Y. (2023). Phase transition,
microstructure and solidification of Ce--La--Fe and Ce--Nd--Fe alloys:
experimental investigation and thermodynamic calculation. Calphad 80,
102506. doi:10.1016/j.calphad.2022.102506

Witusiewicz, V. T., Stryzhyboroda, O., Vinke, S., Bobzin, K. and Hecht,
U. (2023). Experimental study and thermodynamic modelling of the ternary
system Fe--Ni--Si with re-modelling of the constituent binary systems.
Journal of Alloys and Compounds 935, 168118.
doi:10.1016/j.jallcom.2022.168118

Xu, K., Chang, K., Zhou, X., Chen, L., Liu, J., Deng, Z., Huang, F. and
Huang, Q. (2020). Thermodynamic descriptions of the light rare-earth
elements in silicon carbide ceramics. Journal of the American Ceramic
Society 103 (6), 3812--3825. doi:10.1111/jace.17031

Yuan, Y., Pan, F., Li, D. and Watson, A. (2014). The re-assessment of
the Mg--Zn and Fe--Si systems and their incorporation in thermodynamic
descriptions of the Al--Mg--Zn and Fe--Si--Zn systems. Calphad 44,
54--61. doi:10.1016/j.calphad.2013.07.007

Zhang, W., Crivello, J.-C., Matsuoka, Y., Koyama, T. and Abe, T. (2026).
Machine-learning-compatible CALPHAD-type optimization from phase
equilibria by auto-differentiation. arXiv:2608.00516.

Zhou, S., Liu, L., Yuan, X., Zheng, F. and Jin, Z. (2010). Thermodynamic
assessment of La--Si and Mg--La--Si systems. Journal of Alloys and
Compounds 490 (1), 253--259. doi:10.1016/j.jallcom.2009.09.171

\end{document}